\documentclass[10pt]{iopart}
 
\expandafter\let\csname equation*\endcsname\relax
\expandafter\let\csname endequation*\endcsname\relax
 
\usepackage{amsmath, amsbsy, amssymb}
\usepackage{bm}
\usepackage[T1]{fontenc}
\usepackage{xurl}
\usepackage{cite}
\usepackage[unicode=true, bookmarks=true, bookmarksnumbered=true,
            bookmarksopen=true, bookmarksopenlevel=1, breaklinks=false,
            pdfborder={0 0 0}, backref=false, colorlinks=true]{hyperref}
\hypersetup{citecolor=blue,linkcolor=blue,urlcolor=blue}
 
\usepackage[dvipsnames]{xcolor}
 
\usepackage{graphicx}
\usepackage{float}
\usepackage{subcaption}
\usepackage{dcolumn}
\usepackage{placeins}   

\begin{document}

\title{A Workflow for Evaluating Implications of Induced Non-axisymmetric Currents in Fusion Devices}

\author{Thomas Wang$^{1,2,\ast}$, Anson Braun$^{1,2}$, Christopher Hansen$^{1,2}$, Nikolas Logan$^{1,2}$, Matthew Pharr$^{1,2,3}$, Ryan Sweeney$^{4}$, Clayton Myers$^{4}$ and Carlos Paz-Soldan$^{1,2}$}

\address{$^1$ Department of Applied Physics and Applied Mathematics, Columbia University, New York, New York 10027, USA}
\address{$^2$ Columbia Fusion Research Center, Columbia University, New York, New York 10027, USA}
\address{$^3$ Science Division, ITER Organization, 13067 St. Paul-lez-Durance, France}
\address{$^4$ Commonwealth Fusion Systems, Devens, Massachusetts 01434, USA}
\ead{tw3003@columbia.edu}
\vspace{10pt}
\begin{indented}
\item[]$^\ast$ Author to whom any correspondence should be addressed.
\end{indented}
\begin{indented}
\item[]\today
\end{indented}

\begin{abstract}
We present a workflow that couples the three-dimensional electromagnetic modeling code ThinCurr to the Generalized Perturbed Equilibrium Code (GPEC), evaluating the time-independent ideal-MHD plasma response to time-dependent induced 3D currents in conducting structures (e.g. vacuum vessel). These non-axisymmetric induced currents in magnetic fusion devices can lead to dynamic error fields (EFs) that may impact the stability of the confined plasma. The proposed coupling workflow informs time-dependent EFs and their correction better than historical EF assessment approaches, which focus almost exclusively on static EFs and rely on frameworks such as GPEC that assume only static coil currents. As a demonstration, the new workflow is applied to two time-dependent cases in the SPARC tokamak. EFs resulting from induced currents in the vacuum vessel (VV) and other conducting structures generated by plasma current transients are predicted and analyzed for a range of transient timescales. The Runaway Electron Mitigation Coil (REMC) is configured as closed-loop in the device mesh, which is employed to capture the induced REMC current and field screening across timescales. The resulting dominant mode overlap metric remains below the established core-locking threshold. Additional transient EFs with important eddy current effects are evaluated for nominal and shifted divertor coils during strike-point sweeps. The workflow characterizes the amplitudes and phase shifts of the overlap metric induced by eddy currents, demonstrating that error field correction coil (EFCC) can cancel the resulting dominant edge-resonant fields. The workflow thus offers a general means of assessing the stability implications of induced currents and their EFs in present and future devices, informing EF correction implementation and locked-mode avoidance.
\end{abstract}


\maketitle
\ioptwocol

\section{Introduction}

Unintended non-axisymmetric magnetic perturbations in tokamaks, usually called Error Fields (EFs), can trigger instabilities and significantly degrade plasma confinement if not restricted to a sufficiently low level \cite{Callen2011, Boozer2015, LoganSPARCEF}. In particular, the dominant intrinsic EFs (those that are built into rather than applied on the device) have traditionally been attributed to the geometry of the hardware: tilts, shifts, and winding irregularities of the field coils, together with asymmetries in surrounding magnetic materials \cite{LaHaye1992D3DEFLockMode, Buttery1999JETCOMPASSEF}. Such static, low-order perturbations can drive magnetic islands that become stationary (``locked'') in the lab frame, exacerbating radial losses and restricting operation to higher densities to avoid disruption \cite{Scoville1991D3DLockModePrevention, LaHaye1992D3DEFLockMode,Sweeney2026ARCDisruptions}.

This recognition motivated dedicated EF correction coils (EFCCs) on present devices \cite{RobinsonScoville1995D3DEFCC, Buttery1999JETCOMPASSEF} and drove the development of empirical scalings that quantify the field-penetration threshold above which locking is expected \cite{Logan2020EFthresholdscaling, Logan2020EFn2threshold}, informing EFCC design and operation as well as allowable coil assembly tolerances \cite{LoganSPARCEF, Pharr2024ITEREF}. The threshold scalings have been applied to SPARC \cite{CreelySPARC, SweeneySPARCMHD, LoganSPARCEF} and ITER \cite{Lehnen2015ITEREFCC, Pharr2024ITEREF} using the ideal-MHD framework of the Generalized Perturbed Equilibrium Code (GPEC) \cite{Park2007, Park2009, Park2017}. However, while the traditional EF sources are static, additional transient error fields can also arise due to induced currents in nearby conducting structures, which generally contain large asymmetries (e.g., ports) that cannot be easily captured in existing workflows. The high sensitivity of plasma stability to external perturbations motivates a modeling methodology that resolves dynamic, device-specific perturbation sources in both space and time. 

To address this limitation, we introduce a cross-code workflow that couples the 3D thin-conductor electromagnetic modeling of ThinCurr \cite{HansenThinCurr} with the non-axisymmetrically perturbed equilibrium analysis of GPEC, enabling time-resolved evaluation of both the axisymmetric plasma current and the non-axisymmetric device-specific currents in the surrounding coils and walls. Such a development in the extent of EF simulation and assessment empowers more accurate performance evaluations for both EFCCs' design and control \cite{Park2008ITEREFC, Park2011D3DEFC, Foussat2011ITEREFCC, Volpe2015Guiding, Rott2009ASDEXEFCC, Kim2009KSTAREFCC, RobinsonScoville1995D3DEFCC, Buttery1999JETCOMPASSEF, LoganSPARCEF} and broader predictive and adaptive mitigation efforts \cite{Choi2018LockedModeControl, Chen2020ElectrodeBiasing, Akcay2024LockedModePredictor, Yang2024EFDesign}.
    
The structure of this paper is as follows. The paper will start with a comprehensive description of the coupling framework and workflow operation in Section~\ref{1}; then we will present studies on SPARC flat-top transients (Section~\ref{2}) and divertor coil sweep (Section~\ref{3}) as exemplary applications of the workflow for simulating and analyzing magnetic perturbations.

\section{Workflow Description} \label{1}

As the first component of this framework, ThinCurr \cite{HansenThinCurr} (a component tool of the Open FUSION Toolkit \cite{OFTrepo}) uses a boundary finite element method to solve inductive-resistive dynamics among 3D conducting structures in the thin-wall limit. Additional filament elements can also be used to capture coils and other similar structures with specified time-dependent current or voltage waveforms. The code allows for the placement of sampling points to collect time-dependent magnetic signals arising from induced 3D eddy currents in such device-specific structures. These capabilities are well suited for modeling the complex conducting geometries of next-step devices; in fact, the code has already been utilized to design conducting structures for SPARC \cite{CreelySPARC, Izzo2025SPARCDisruption, BatteySPARCREMC, Izzo2024SPARCD3DREMC}, including its runaway electron mitigation coil (REMC) that serves as a primary source of the EFs analyzed in this work. 
    
To evaluate the core plasma impact of these time-varying currents, the EFs calculated by ThinCurr at each selected time are fed directly as external perturbations into the GPEC suite for non-axisymmetric stability and perturbed equilibrium. This coupling allows us to extend the applicability of GPEC’s stability calculations and map the resulting plasma response and confinement impacts from a broad range of transient error field sources. It is important to note that using GPEC's ideal-MHD solutions as snapshots of plasma response implicitly assumes that the external perturbation varies slowly compared with the Alfv\'enic timescale for establishing ideal-MHD force balance \cite{Park2009}.
    
A streamlined workflow and a tailored utility Python class were designed to systematically leverage ThinCurr's current simulation versatility alongside GPEC's stability calculations, facilitating efficient assessments and a user-friendly experience. The workflow explicitly establishes the principles and procedures for ThinCurr simulation and GPEC analysis across diverse operational scenarios, while also providing insightful visualizations of the real-space, spectral, and temporal information of the perturbation and the response.
    
The following subsections present a detailed description of the ThinCurr-GPEC coupling workflow for time-dependent magnetic perturbation analysis. Representative visualizations were selected to showcase the SPARC stability analysis of the induced REMC currents and 3D eddy currents during a flat-top plasma transient.

\subsection{Inputs for ThinCurr modeling and simulation}
    
\begin{figure}[htbp]
    \centering
    \includegraphics[width=\linewidth]{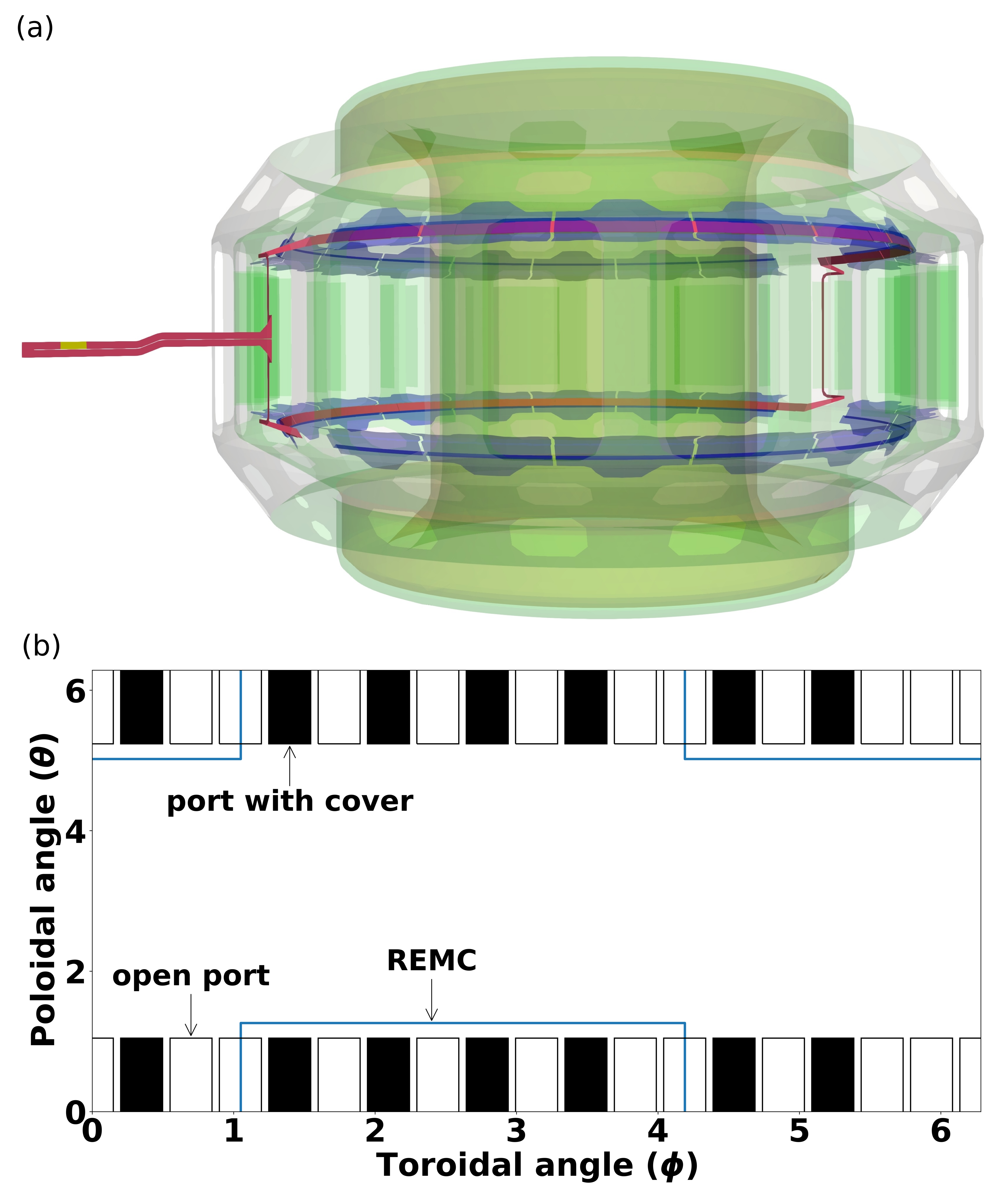}
    \caption{The SPARC device conducting structure. (a) The unstructured triangular mesh with $n=1$-shaped SPARC REMC (magenta, with a yellow jumper on its lead) and the VV. (b) The approximate positions of the VV port openings, their uneven covers in the standard mesh, and the REMC.}
    \label{fig:Mesh}
\end{figure}

The three initial inputs for ThinCurr include an unstructured triangular mesh file representing the device's passive conductors, a definition of the active coil filament positions (e.g., PF coils), and the current in each coil over time. For this work, the SPARC VV (including conducting covers to its port openings to approximate antennas and other conducting port contents) and the REMC \cite{BatteySPARCREMC, Izzo2024SPARCD3DREMC, Izzo2025SPARCDisruption} were included in the model (Fig.~\ref{fig:Mesh}a). To illustrate the model's capabilities and represent the planned operations in SPARC, the REMC circuit is closed in the studies presented here. The implications of the switchless SPARC REMC are also informative for future machines including ARC and ultimately fusion power plants, where sustained neutron irradiation and thermal loads are expected to compromise electrical insulation in VV, thus motivating closed-circuit REMC designs \cite{Sweeney2026ARCDisruptions}. As the major contributor to non-axisymmetric perturbation, the REMC was modeled as a narrow, ribbon-like surface with a constant surface resistivity, as in \cite{BatteySPARCREMC} (Figs.~\ref{fig:Mesh}a, b). Additionally, since the uneven toroidal pattern of the port covers (Fig.~\ref{fig:Mesh}b) contributes a non-axisymmetric perturbation from the VV alone, another mesh without any port covers was developed to isolate their effects in the analyses discussed in Sections~\ref{2} and~\ref{3}.
    
\begin{figure}[htbp]
    \centering
    \includegraphics[width=\linewidth]{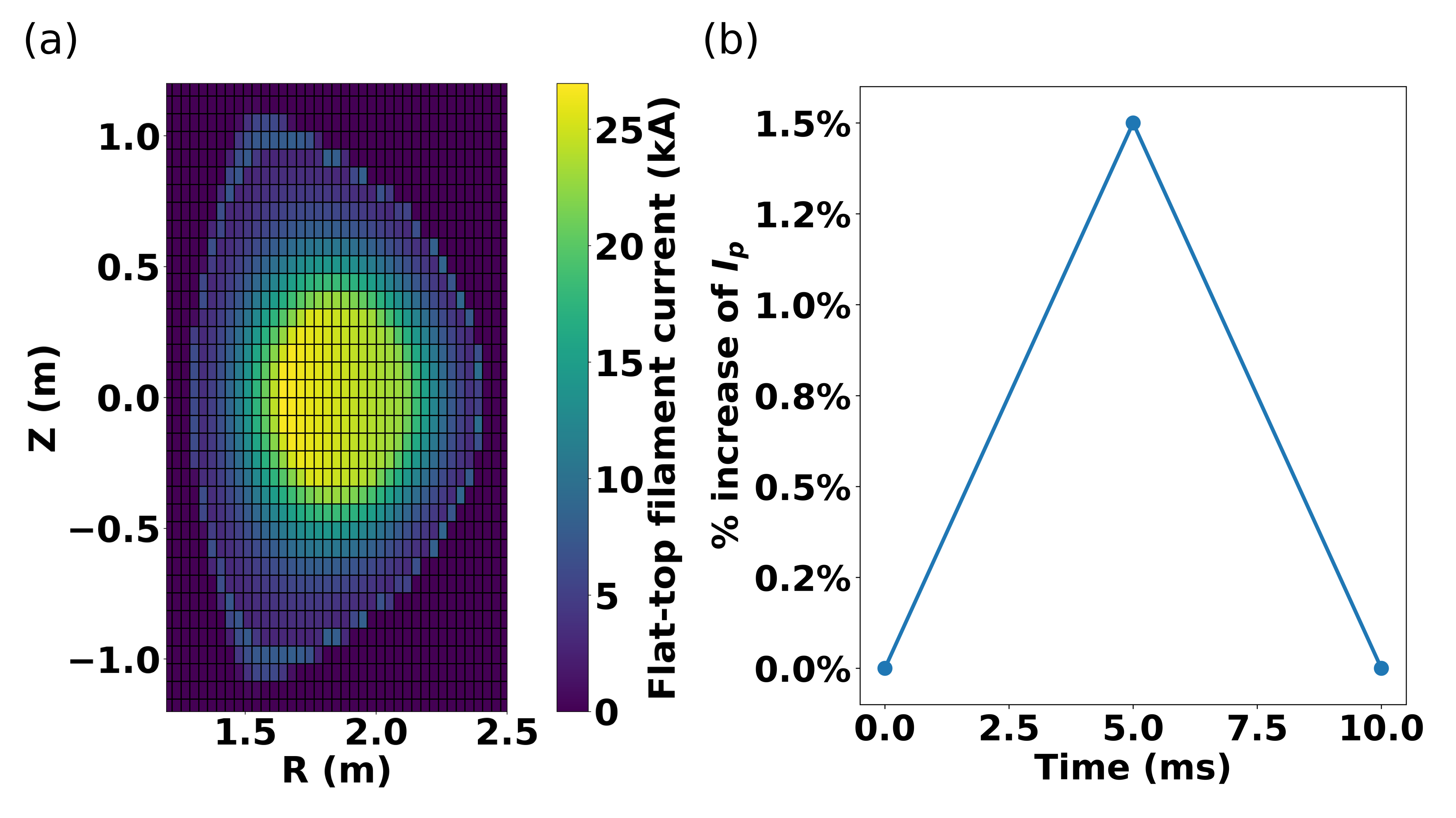}
    \caption{The driving flat-top plasma transient's spatial distribution and temporal waveform as inputs for ThinCurr. (a)  Axisymmetric plasma filaments, with current distribution interpolated from the chosen flat-top equilibrium. (b) The triangular waveform with \(T_{width} = 10\text{ ms}\) simulating flat-top plasma current transients.}
    \label{fig:Drive_transient}
\end{figure}

Next, a 2D equilibrium describing a flat-top of the primary reference discharge \cite{CreelySPARC} was chosen to generate the other two inputs. The equilibrium current distribution, originally defined on the Grad–Shafranov grid, was represented at reduced spatial resolution by a set of discrete axisymmetric filaments, each located at a position $\bm{r}_i$ and carrying current from the surrounding cross-sectional area $A_{i}$. The filament current instantaneous amplitudes $I_{i}$ (Fig.~\ref{fig:Drive_transient}a) were obtained by interpolating from the source term of the Grad-Shafranov solution on the original grid
\begin{equation}
I_{i} = J_{\phi}(\bm{r}_i) A_{i} = \left[R P' + \frac{FF'}{\mu_0 R}\right]_{\bm{r}_i} A_{i}.
\end{equation}
Edge-localized modes (ELMs) and rapid changes in auxiliary heating can produce percent-level plasma current variations \cite{Sweeney2026ARCDisruptions} fast enough to induce significant currents in conducting structures, whose magnetic implications can be analyzed by our workflow. To simulate the plasma current transient, a linear scaling function was applied uniformly to all filament currents of a flat-top equilibrium, preserving the spatial profile while prescribing a triangular waveform with a representative $1.5\%$ peak increase in current and a total duration of $T_{width}$. For this Section, this triangular waveform was chosen to span \(T_{width} = 10\text{ ms}\) (Fig.~\ref{fig:Drive_transient}b); in Section~\ref{3}, analyses of transients with various $T_{width}$ will be introduced.
    
\subsection{Model initialization and field sampling configuration}
    
\begin{figure}[htbp]
        \centering
        \begin{subfigure}[c]{\linewidth}
            \centering
            \includegraphics[width=\linewidth]{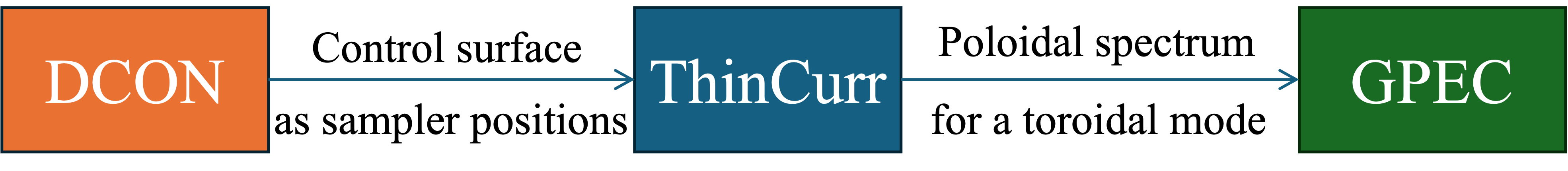}
        \end{subfigure}
        \caption{Diagram showing connections among DCON, ThinCurr, and GPEC through the magnetic samplers. DCON defines sampler positions for the ThinCurr model, and the ThinCurr simulation collects magnetic fields whose poloidal spectrum can be passed to GPEC.}
        \label{fig:Sensor_workflow}
    \end{figure}

\begin{figure}[htbp]
    \centering
    \includegraphics[width=\linewidth]{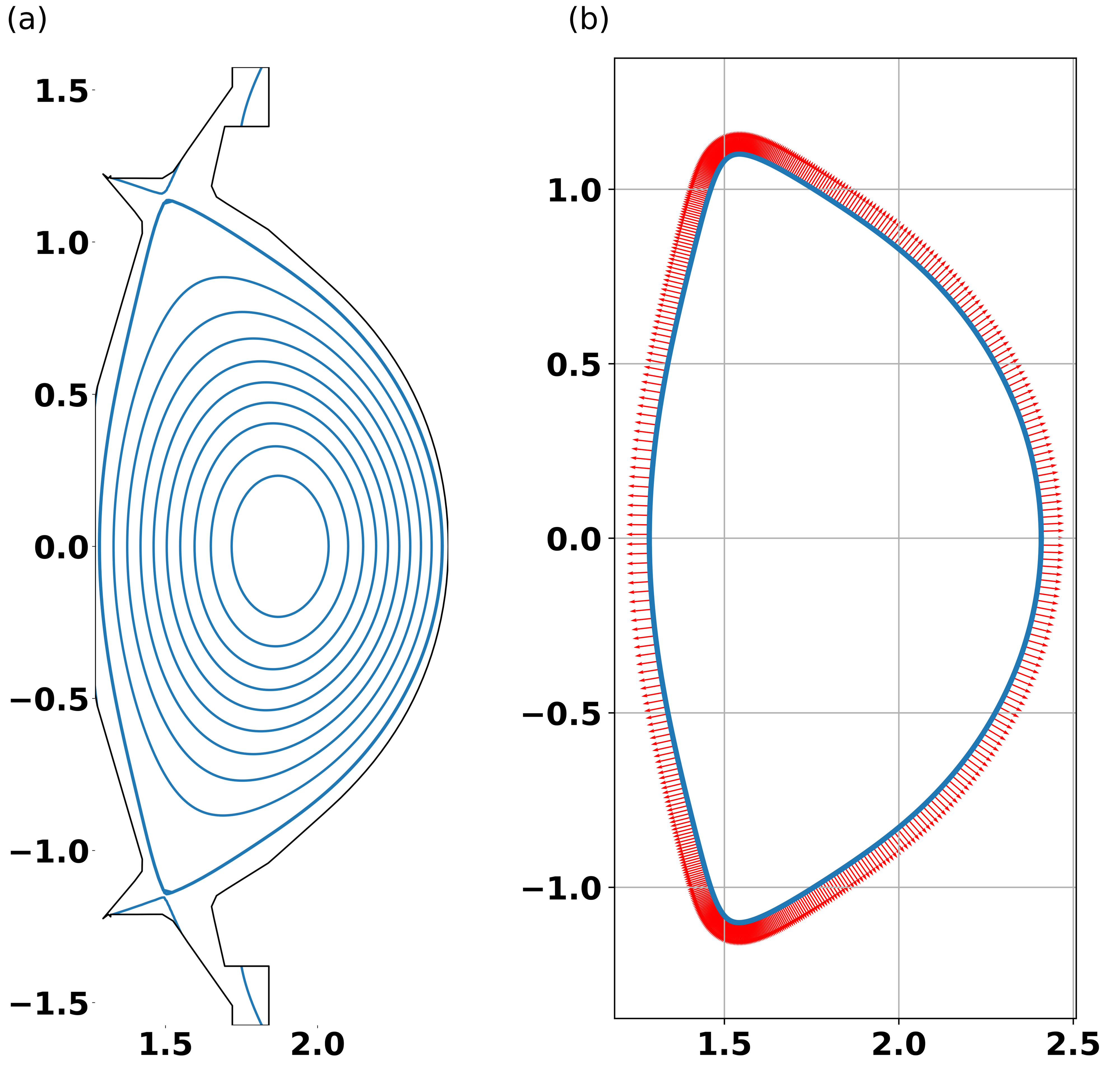}
    \caption{Equilibrium and outward-normal magnetic field sampler placement for the SPARC flat-top equilibrium. (a) The poloidal flux $\Psi$ contour of the flat-top equilibrium. (b) The control surface (blue trace) discretized in Hamada coordinates, where the red arrows indicate the outward normal vectors.}
    \label{fig:GPEC_to_Mesh}
    \end{figure}

ThinCurr is initialized first with the mesh of thin conductors and time-dependent current filaments, and sampling positions are defined to collect the magnetic fields calculated by ThinCurr, which can be post-processed for other codes (e.g., GPEC) if one desires to study the plasma magnetic implications of (induced) currents (Fig.~\ref{fig:Sensor_workflow}). Functionality-wise, the workflow allows defining any existing type of magnetic field sampler in ThinCurr on any 3D positions. However, for coupling to GPEC, Mirnov-like outward-normal samplers should be utilized, and they should be placed on a closed ``control'' surface — the toroidal extension of the plasma boundary calculated by running DCON \cite{GlasserDCON} (interfaced through GPEC), which identifies a stable edge truncation of an equilibrium within a designated $\Psi_N$ interval in the edge. In this study of transients, the same flat-top equilibrium informing the plasma filament distribution (Fig.~\ref{fig:GPEC_to_Mesh}a) was used to generate this control surface. The spacing on it was chosen to be distributed evenly in Hamada coordinates (Fig.~\ref{fig:GPEC_to_Mesh}b) for tighter, more efficient poloidal mode spectra for GPEC calculations. The PEST coordinate system is also available.

To collect the perturbed magnetic fields on the control surface, the Python utility class is initialized as an interface for distributing the normal magnetic field samplers over the control surface, which can be integrated into the ThinCurr model by calculating their mutual inductance matrices. In the example case presented, $60$ equally spaced poloidal boundary planes constitute the toroidally extended control surface, each containing 512 field samplers.
    
    \subsection{ThinCurr simulation, Fourier analysis, and coupling to GPEC}
    
With magnetic samplers configured via the interface, the workflow proceeds by calling relevant functions of the ThinCurr model to establish electromagnetic couplings among all conductors and probes in the 3D system. To accurately capture the eddy currents — the highlight of ThinCurr's capability — the model computes global magnetic interactions across the entire structure.
    
\begin{figure}[htbp]
    \centering
    \begin{subfigure}[c]{\linewidth}
        \centering
        \includegraphics[width=\linewidth]{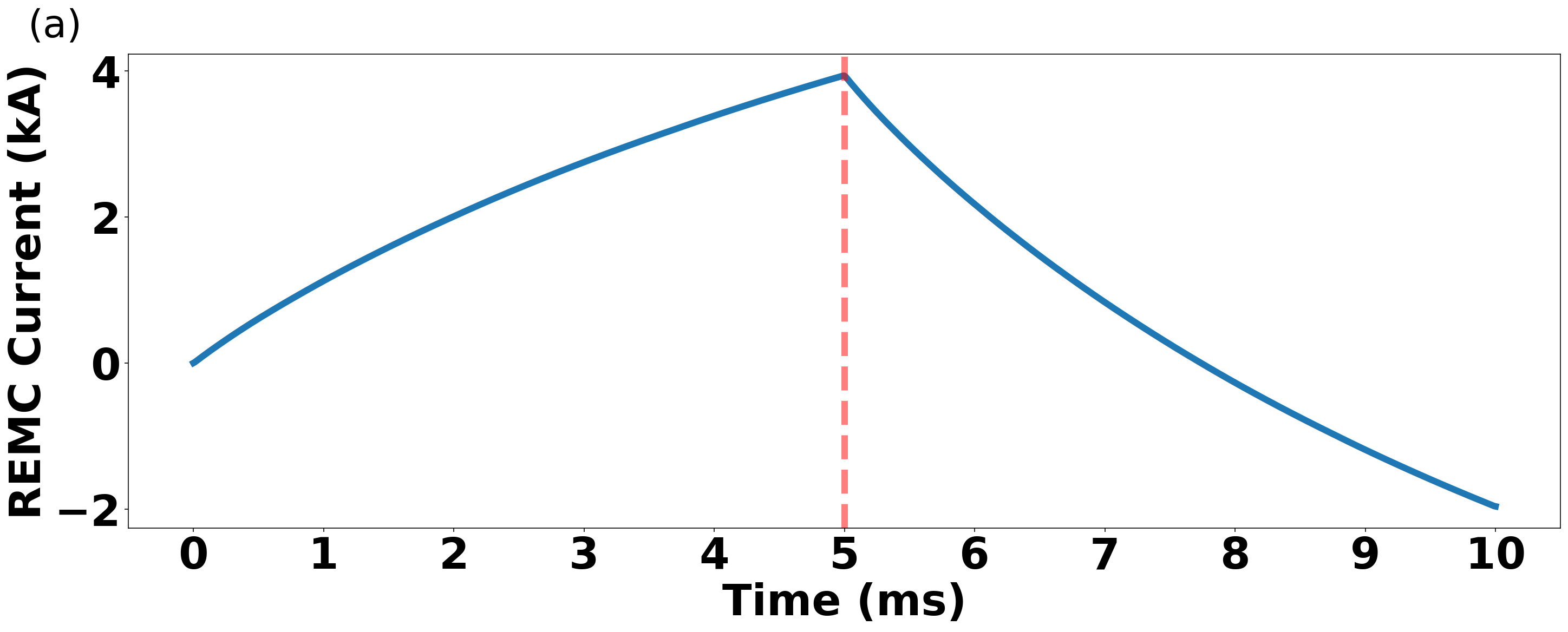}
        \label{fig:Workflow_outputs_raw:a}
    \end{subfigure}
        
    \begin{subfigure}[c]{\linewidth}
        \centering
        \includegraphics[width=\linewidth]{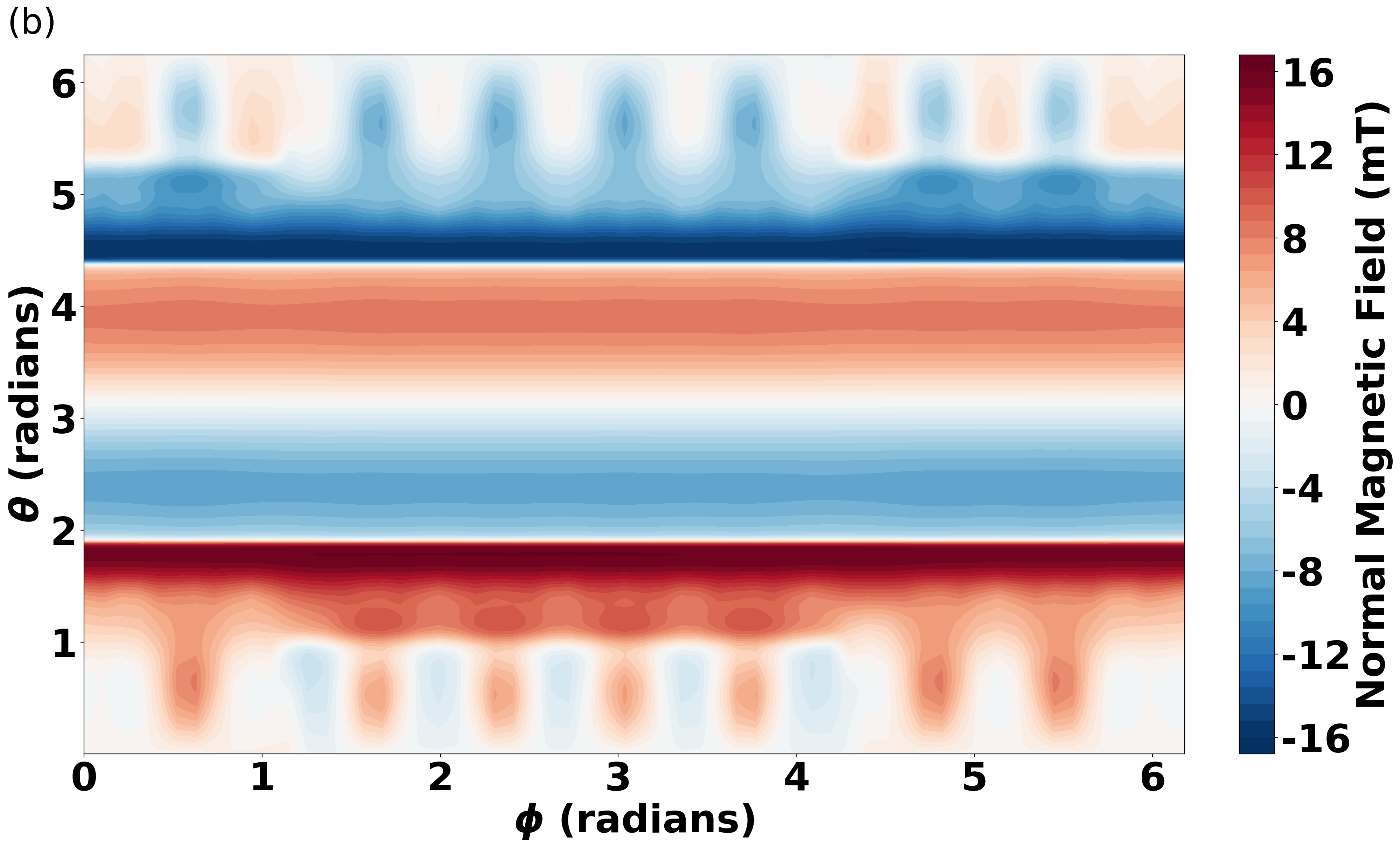}
        \label{fig:Workflow_outputs_raw:b}
    \end{subfigure}
    
    \begin{subfigure}[c]{\linewidth}
        \centering
        \includegraphics[width=\linewidth]{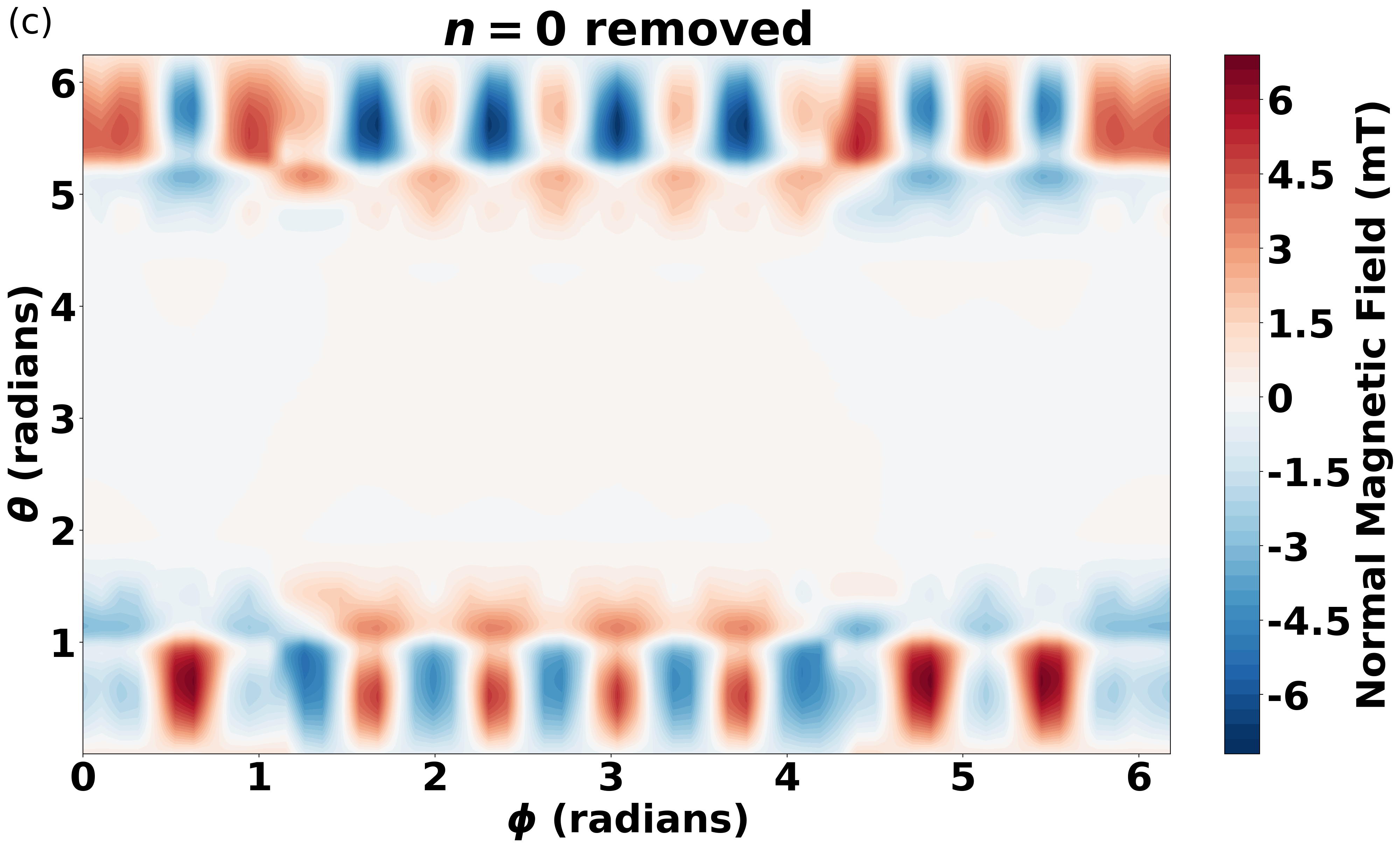}
        \label{fig:Workflow_outputs_raw:c}
    \end{subfigure}
    \caption{Outputs of the time-dependent ThinCurr simulation of the flat-top transient. (a) Induced REMC current versus time; the time of maximum current ($t_{peak}=5\text{ ms}$) is marked. (b) Normal magnetic field measured on the control surface at $t_{peak}$, resulting from the induced REMC current and eddy currents. (c) The previous contour with the $n=0$ background removed for a clearer demonstration of the non-axisymmetric field and REMC's contribution.}
    \label{fig:Workflow_outputs_raw}
    \end{figure}

Using the files mentioned above as inputs, the workflow utilizes the ThinCurr model to simulate the driving filaments and the induced currents in time, during which the magnetic samplers collect the fields from the induced currents only (for fixed-frequency AC drives, options are available for solving the system in frequency space; details will be elaborated in Section~\ref{3}). For the example study of a flat-top transient, the induced REMC current (Fig.~\ref{fig:Workflow_outputs_raw}a) increases (until $t_{peak}=5\text{ ms}$) and decreases in response to the inductive triangular filament drive. In the outward-normal magnetic field contour (Figs.~\ref{fig:Workflow_outputs_raw}b, c) at $t_{peak}$, the REMC perturbation can be identified as the $n=1$ toroidal structures that are poloidally localized near $\theta = 1$ and $5$.

\begin{figure}[htbp]
    \centering
    \begin{subfigure}{\linewidth}
        \centering
        \includegraphics[width=\linewidth]{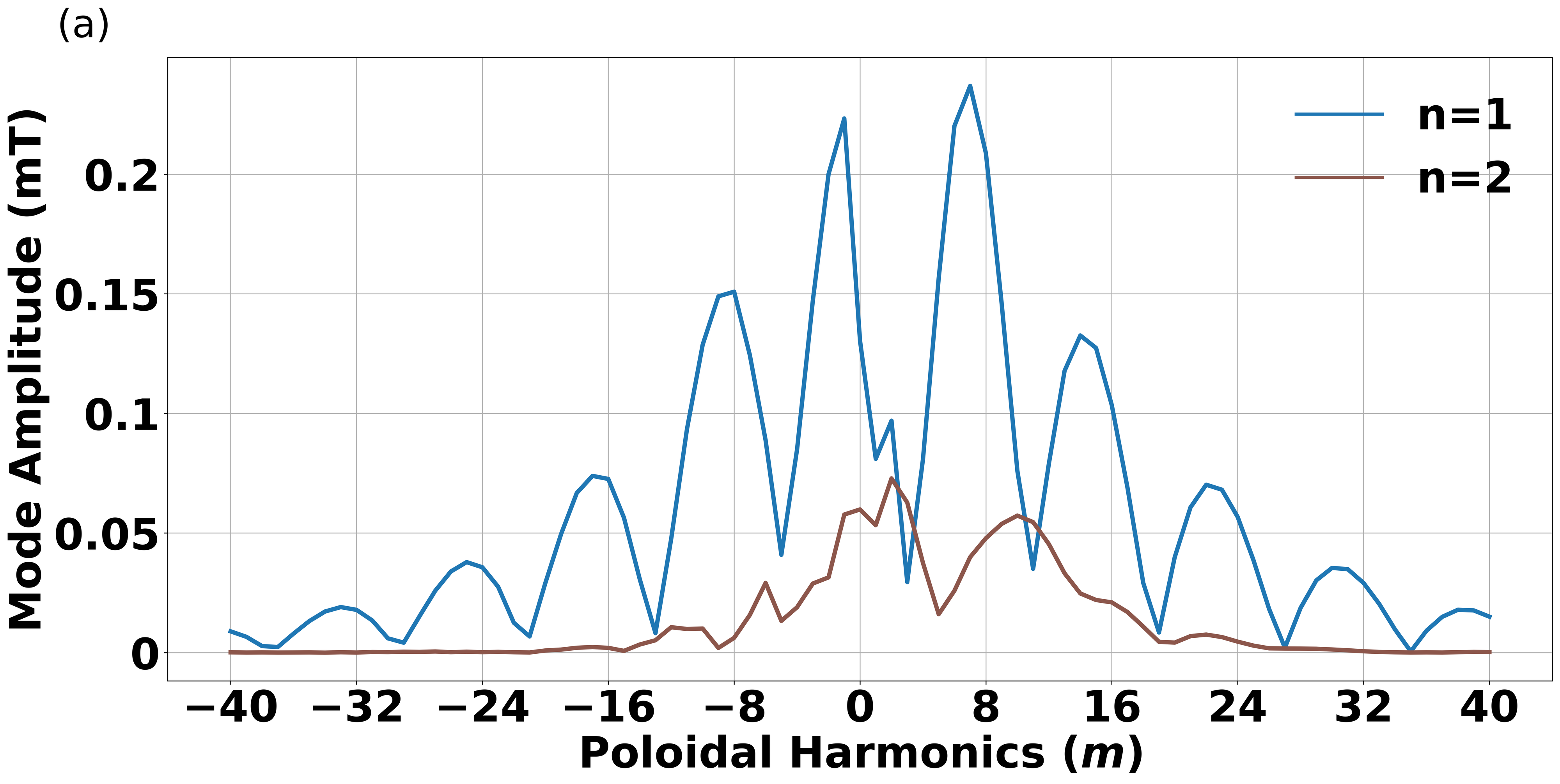}
        \label{fig:Workflow_outputs_FFT:a}
    \end{subfigure}
    \begin{subfigure}{\linewidth}
        \centering
        \includegraphics[width=\linewidth]{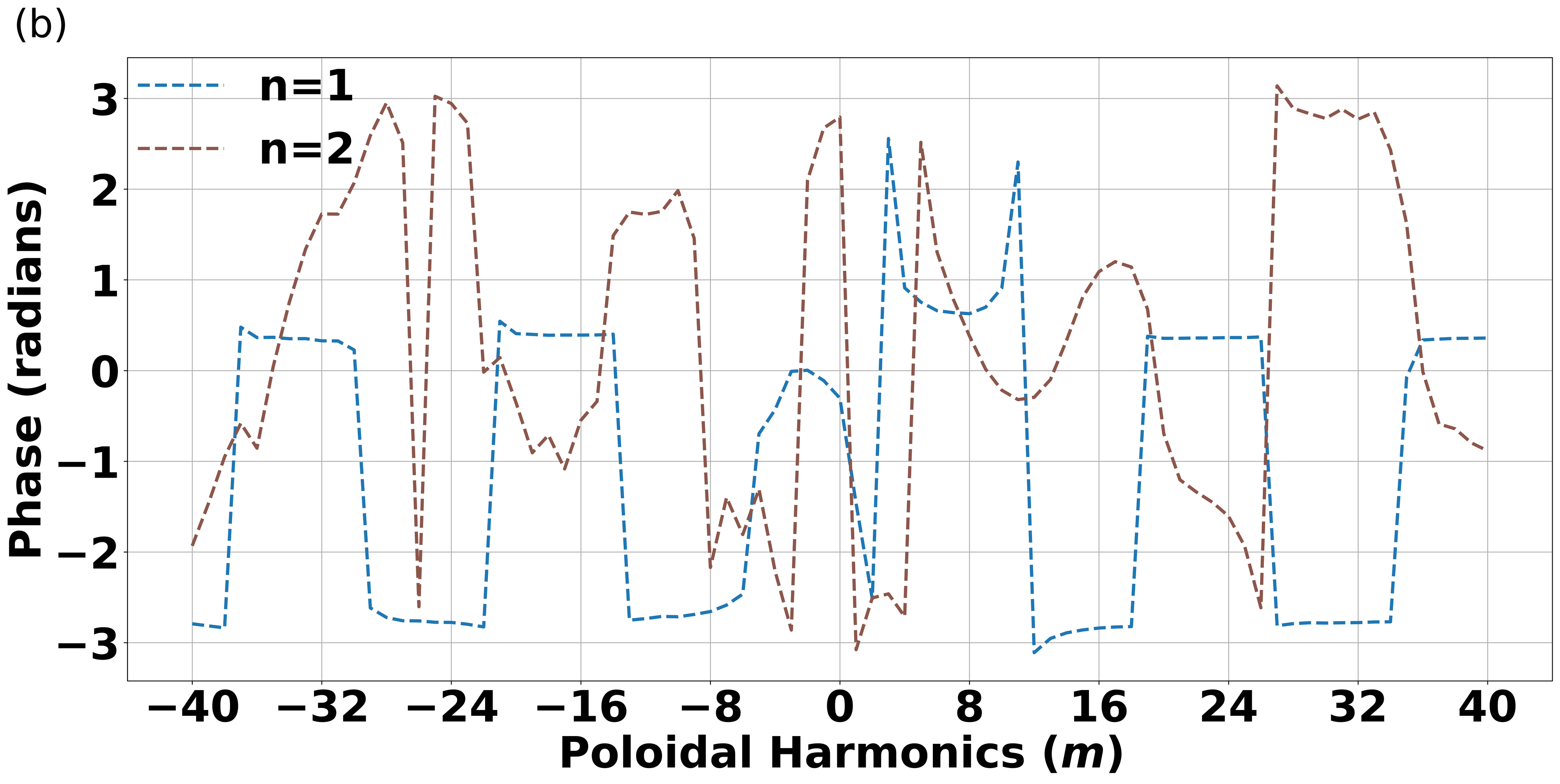}
        \label{fig:Workflow_outputs_FFT:b}
    \end{subfigure}
    \begin{subfigure}{\linewidth}
        \centering
        \includegraphics[width=\linewidth]{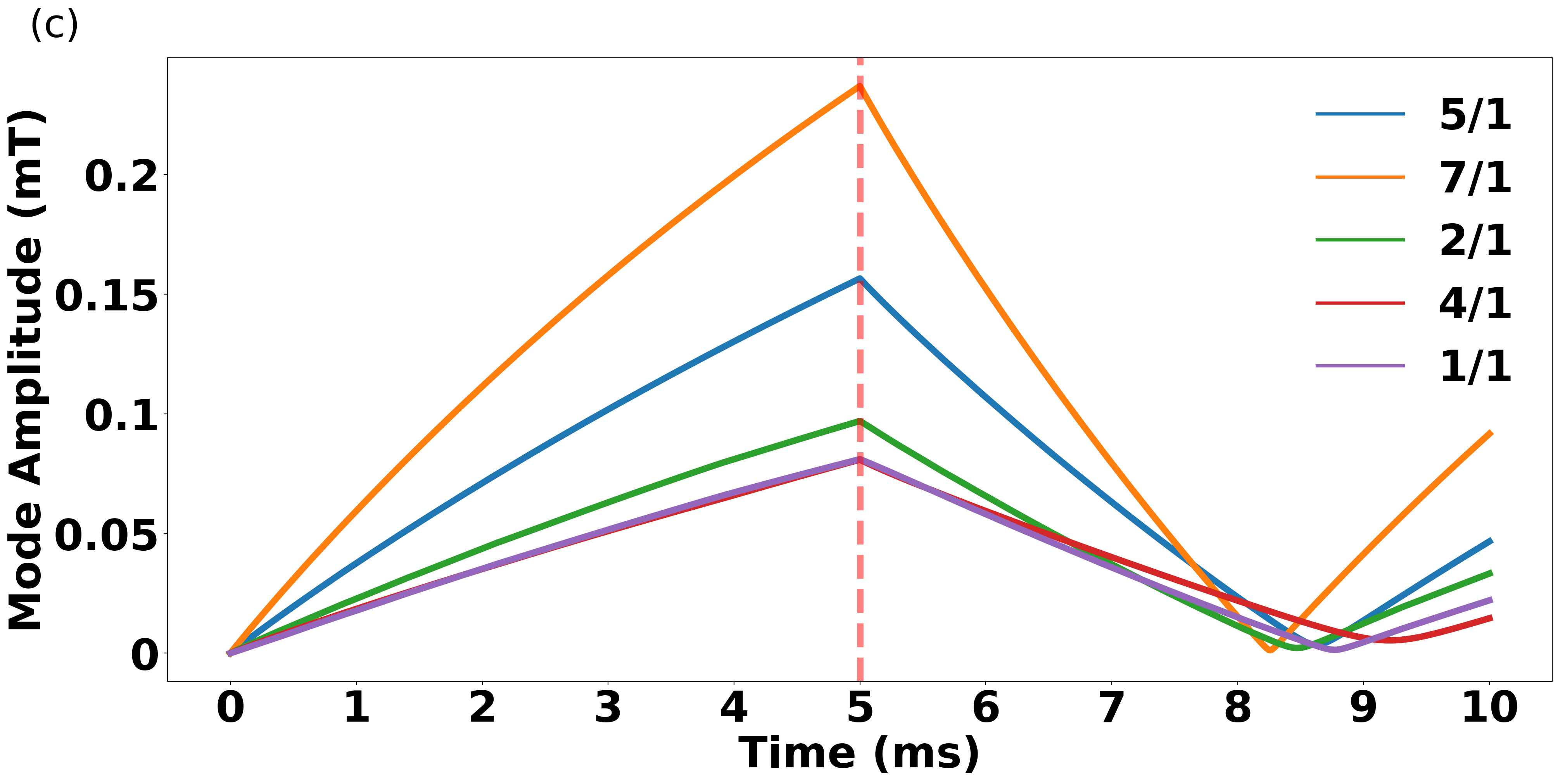}
        \label{fig:Workflow_outputs_FFT:c}
    \end{subfigure}
    \caption{Sample visualizations from the Fourier analysis (in Hamada coordinates) of the normal magnetic fields collected during the flat-top transient. (a) The absolute amplitudes of two truncated poloidal spectra at $t_{peak}$. (b) The relative phases between the real and imaginary components for each spectrum. (c) The time evolution of the several \(m/n\) modes' absolute amplitudes.}
    \label{fig:Workflow_outputs_FFT}
    \end{figure}

The workflow can also perform Fourier analysis on the magnetic fields through the Python utility class, which contains 1D and 2D Fast Fourier Transform (FFT) functions in Hamada and PEST coordinates for generating various visualizations. For example, the poloidal harmonic amplitudes at $t_{peak}$ (Figs.~\ref{fig:Workflow_outputs_FFT}a, b) highlight the strong $n=1$ modes due to the REMC, and the time traces of some of those modes (Fig.~\ref{fig:Workflow_outputs_FFT}c) track the corresponding $n=1$ resonant magnetic perturbations during the transient.
    
\begin{figure}[htbp]
    \centering
    \includegraphics[width=\linewidth]{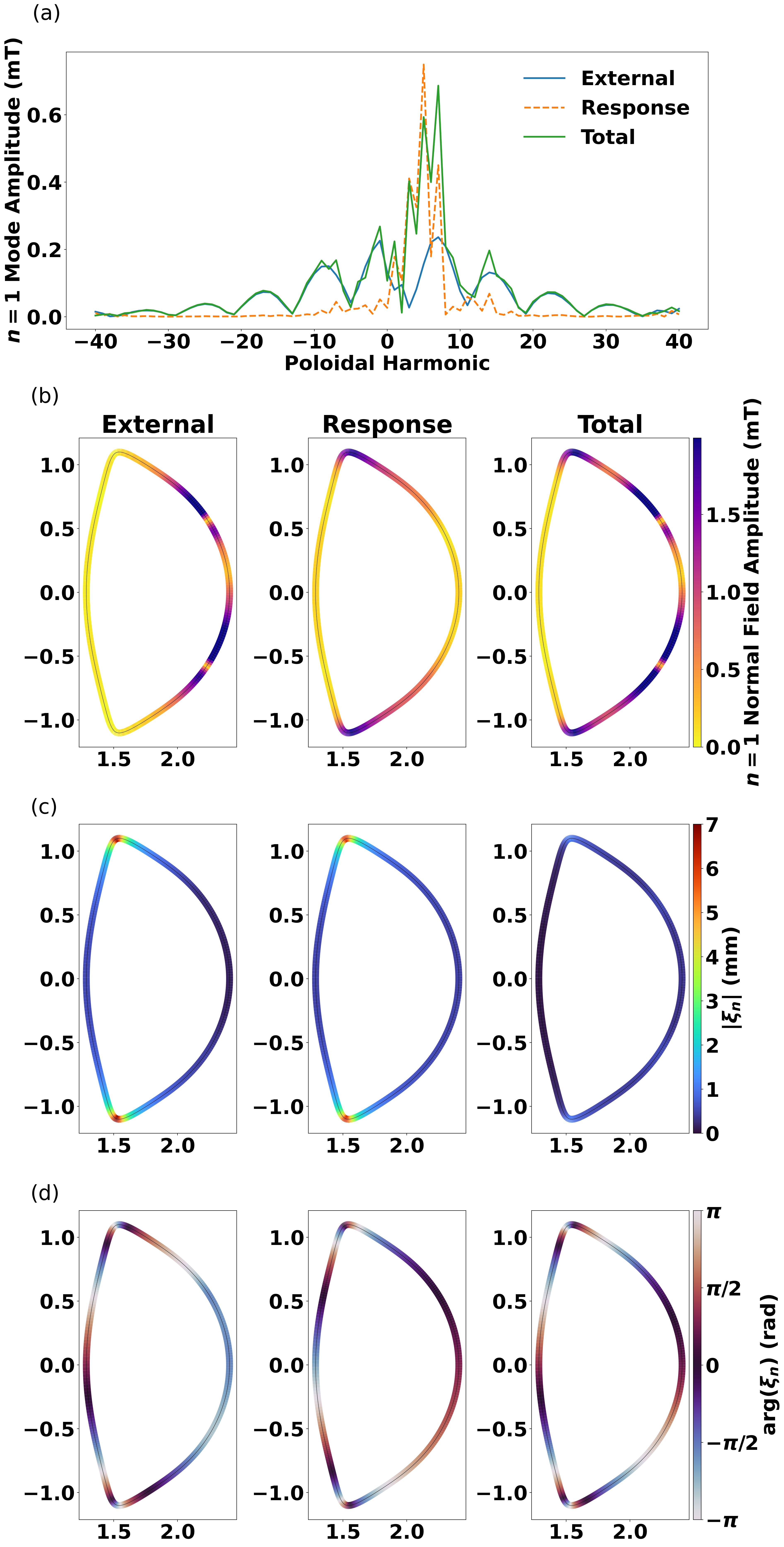}
    \caption{Spectral (in Hamada coordinates) and real-space demonstrations of GPEC \(n=1\) calculations of the plasma response for the perturbed flat-top equilibrium at $t_{peak}$ of the $T_{width} = 10\text{ ms}$ transient. (a) The \(n=1\) spectra. (b) The absolute magnitude of the complex $n=1$ normal fields (calculated from a 2D inverse Fourier transform (IFT)) on the control surface. (c) The absolute magnitude and (d) the phase of the $n=1$ complex normal displacements $\xi_n(\theta)$ on the control surface.}
    \label{fig:GPEC_summary}
    \end{figure}

Utilizing the SURFMN \cite{SchafferSURFMN} or the VACUUM 3D \cite{ChanceVACUUM3D} file formats, the interface generates a file encoding the normal field's poloidal spectra for a chosen toroidal mode and time, which can be fed into GPEC as the external perturbation to the same equilibrium that DCON previously utilized to calculate the control surface (Fig.~\ref{fig:Sensor_workflow}). GPEC solves for the equilibrium perturbed by one toroidal mode per run; since the \(n=1\) mode is by far the dominant toroidal asymmetry due to the structure of the REMC, we will limit ourselves to that mode in this study. For the example transient analysis, figure~\ref{fig:GPEC_summary} presents GPEC \(n=1\) calculations of the flat-top equilibrium perturbed by the REMC current and eddy currents at $t_{peak}$. The poloidal spectra are wide, with strong plasma response within $m=0\text{--}8$ (Fig.~\ref{fig:GPEC_summary}a). On the control surface, prominent field structures near $\theta = 1$ and $5$ dominate the external and total perturbations (Figs.~\ref{fig:GPEC_summary}b, c), aligning with expectations of REMC effects (Fig.~\ref{fig:Workflow_outputs_raw}c).
    
\section{Implications of Eddy Currents in Flat-Top Transients of Various Widths}\label{2}

Plasma transient events can cause current fluctuations that induce significant eddy currents in surrounding conductive structures during flat-top operation. Therefore, closed-circuit operation of the $n=1$-shaped REMC might cause a significant risk of locked modes in the core of the plasma during flat-top transients. In the previous section, a triangular waveform (Fig.~\ref{fig:Drive_transient}b) with a fixed width ($T_{width} = 10\text{ ms}$) and a $1.5\%$ peak rise was superimposed onto the poloidal plasma current distribution (Fig.~\ref{fig:Drive_transient}a) as the current drive for inducing REMC current and eddy currents. Since the perturbation scales linearly with the peak rise and the GPEC calculation linearly relates to the perturbation amplitude, the $1.5\%$ peak rise was left unchanged, and the transient width became our target variable. Thus, waveforms with the same percentage peak rise but different $T_{width}$ values were applied to the same flat-top equilibrium, with each going through a time-dependent simulation and being analyzed at its own $t_{peak}$. The input mesh and its regional resistivities were adjusted to represent four scenarios: a full mesh (REMC + VV + port covers), only the REMC (sharing the same currents at previous $t_{peak}$ values, which requires current-based rescaling explained below), the VV + port covers (REMC removed), and the bare VV without port covers.

In GPEC's mode structure analysis, the $n=1$ toroidal field ($B_{T}$) normalized ``dominant mode overlap'' metric $\delta$ was used to quantify the susceptibility of the SPARC plasma core to static EFs \cite{LoganSPARCEF}; it has been extensively elaborated and utilized in other EF assessment and mitigation efforts \cite{Park2008ITEREFC, 
Park2011D3DEFC, Paz-Soldan2014D3DEFC, Logan2016PlasmaResponse, Logan2021CoilDesign, Logan2020EFthresholdscaling, Logan2020EFn2threshold}. The coordinate-invariant \cite{Pharr2026CoordinateInvariantFourier} metric is defined as: \begin{equation}\label{eq:2} \delta \equiv \frac{\left| \bm{v^\dagger_{1}} \bm{\tilde{b}^x}\right|}{B_{T}} \end{equation} where $\bm{\tilde{b}^x}$ is the $n=1$ poloidal spectrum of the square-root-area-weighted surface-normal field from the external perturbation, and $\bm{v_{1}}$ represents the ``dominant mode'' --- the unit vector along which the external poloidal spectrum contributes most strongly to driving core resonances. To acquire the $\delta_{peak}$ values for the REMC-only fields, we utilized the fact that the fixed REMC geometry causes its field to scale linearly with current. A $\delta$ per $\text{kA}$ REMC current coefficient ($1.346\times 10^{-5}\text{ kA}^{-1}$) could thus be derived from a single REMC-only run, which was multiplied by the peak REMC current from the full-mesh transient simulations, yielding an array of REMC $\delta_{peak}$ values. This approach isolates the shielding effect of the eddy currents for a direct comparison between scenarios.

\begin{figure}[htbp]
    \centering
    \includegraphics[width=\linewidth]{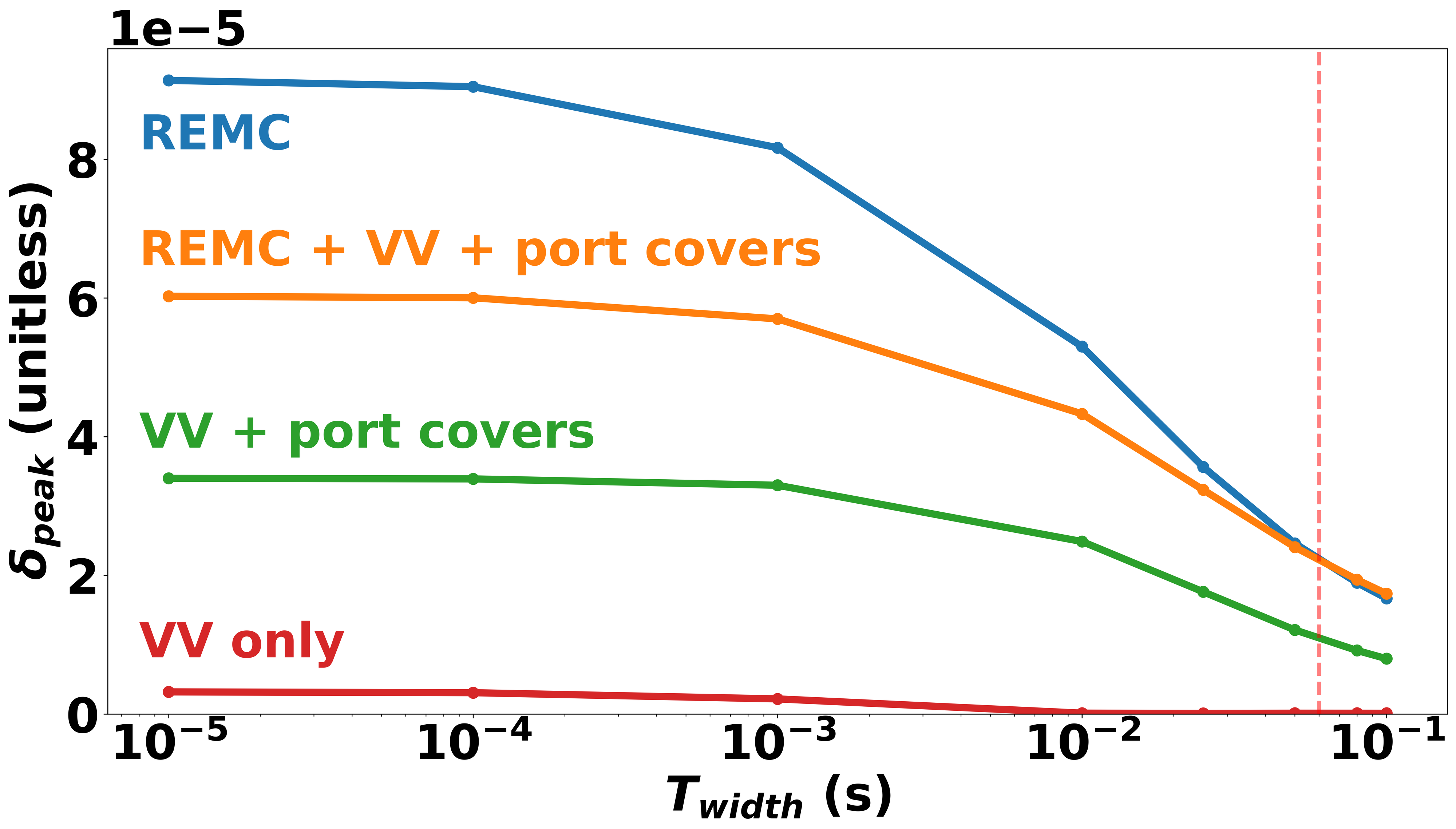}
    \caption{The $n=1$ dominant mode overlap magnitude $\delta_{peak}$ at the time of maximum REMC current $t_{peak}$ of triangular flat-top transients sharing the same peak rise ($1.5\%$ of the plasma current) but different $T_{width}$. Used as a reference limit, the REMC-only case captures the bare REMC field rescaled to the same peak REMC currents as in the full-mesh case (REMC + VV + port covers), and the two lines cross at $T_{width} \approx 6 \times 10^{-2}\text{ s}$. Without the REMC, the overlap due to VV and port covers drops significantly, and even more so when port covers are removed.}
    \label{fig:delta}
\end{figure}

Executing this workflow yielded the results shown in Figure~\ref{fig:delta}, where $\delta_{peak}$ represents the dominant mode overlap at $t_{peak}$ for each run. Apart from the expected increase in overlap due to the $n=1$ REMC, Figure~\ref{fig:delta}a shows that all cases plateau at small $T_{width}$ and fall off as $T_{width}$ grows. This downward trend follows because longer $T_{width}$ values, with a fixed transient peak rise, would both reduce the rate of change of the plasma current --- weakening the induced currents in conductive structures --- and increase resistive dissipation. For faster transients, the rapid change continuously generates wall eddy currents that outpace resistive dissipation; these currents screen the REMC field via Lenz's Law, yielding a lower $\delta_{peak}$ for the full-mesh case than the REMC-only case (a decrease of $34\%$ at $T_{width}=10^{-5}\text{ s}$). For slow events, where the transient outlasts the VV wall time ($\tau_{L/R}$), the REMC mirror current dies off by $t_{peak}$, weakening the screening and raising the full-mesh overlap per $\text{kA}$. Nevertheless, the REMC current at $t_{peak}$ falls even faster, so $\delta_{peak}$ keeps decreasing with $T_{width}$. Although eddy currents begin to exacerbate the pure REMC overlap from $T_{width} \approx 6 \times 10^{-2}\text{ s}$ onward, the value is longer than any proper time scale in a physical fusion scenario. The non-axisymmetric port covers are also demonstrated here as capable of contributing considerably to the total dominant mode overlap across all timescales. Nevertheless, for all the simulated transients with a peak rise of $1.5\% \ I_{p}$, the VV screening keeps the overlap well below $\delta_{c} = 1.1 \times 10^{-4}$ --- the nominal projection of the critical locking threshold (fitted on Ohmic, L-mode, and H-mode SPARC plasma parameters) \cite{LoganSPARCEF}.

\section{Implications of Eddy Currents Induced by Divertor Coil Sweep}\label{3}

\begin{figure}[htbp]
    \centering
    \includegraphics[width=\linewidth]{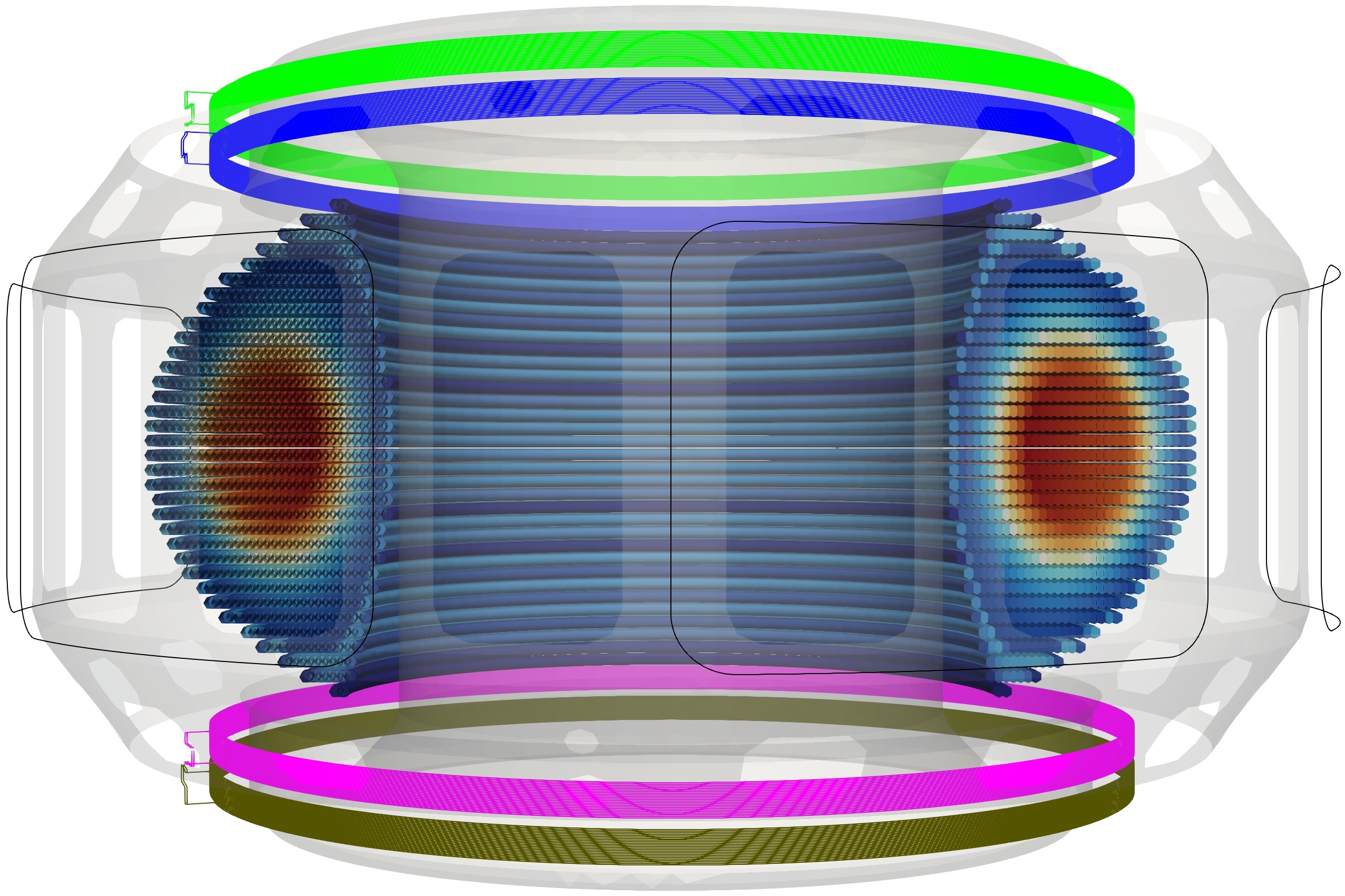}
    \caption{The SPARC divertor coils (each modeled as a single toroidally concentric filament winding through 24 loops with non-axisymmetric leads), the six midplane window-frame EFCCs (92 turns per coil), and axisymmetric filaments representing the selected flat-top plasma equilibrium. (The updated design of SPARC decreases the number of DIVC loops to 23.)}
    \label{fig:div_coil}
\end{figure}

Unlike plasma transients, external current sources --- such as time-varying divertor coil currents from strike-point sweeping --- can directly perturb the plasma while simultaneously inducing phase-lagging eddy currents in the VV due to inductive coupling. Because the total perturbation is a superposition of both, quantifying these phase shifts and amplitude modifications is essential for accurate time-dependent EF correction. To this end, we utilized ThinCurr's capability to calculate the frequency response of the resistive thin walls and sensors to fixed-frequency alternating coil currents. This workflow is demonstrated below by studying the previous flat-top equilibrium perturbed by a $1\text{ Hz}$, $I_{DIVC} = 1\text{ kA}$ per-coil sweep of the four divertor coils (Fig.~\ref{fig:div_coil}). Since each coil wraps around 24 times (reduced to 23 in the updated DIVC design), it produces an effective EF of $24\text{ kA-turn}$ current flow. The REMC was turned off in this study.

\begin{figure}[htbp]
    \centering
    \includegraphics[width=\linewidth]{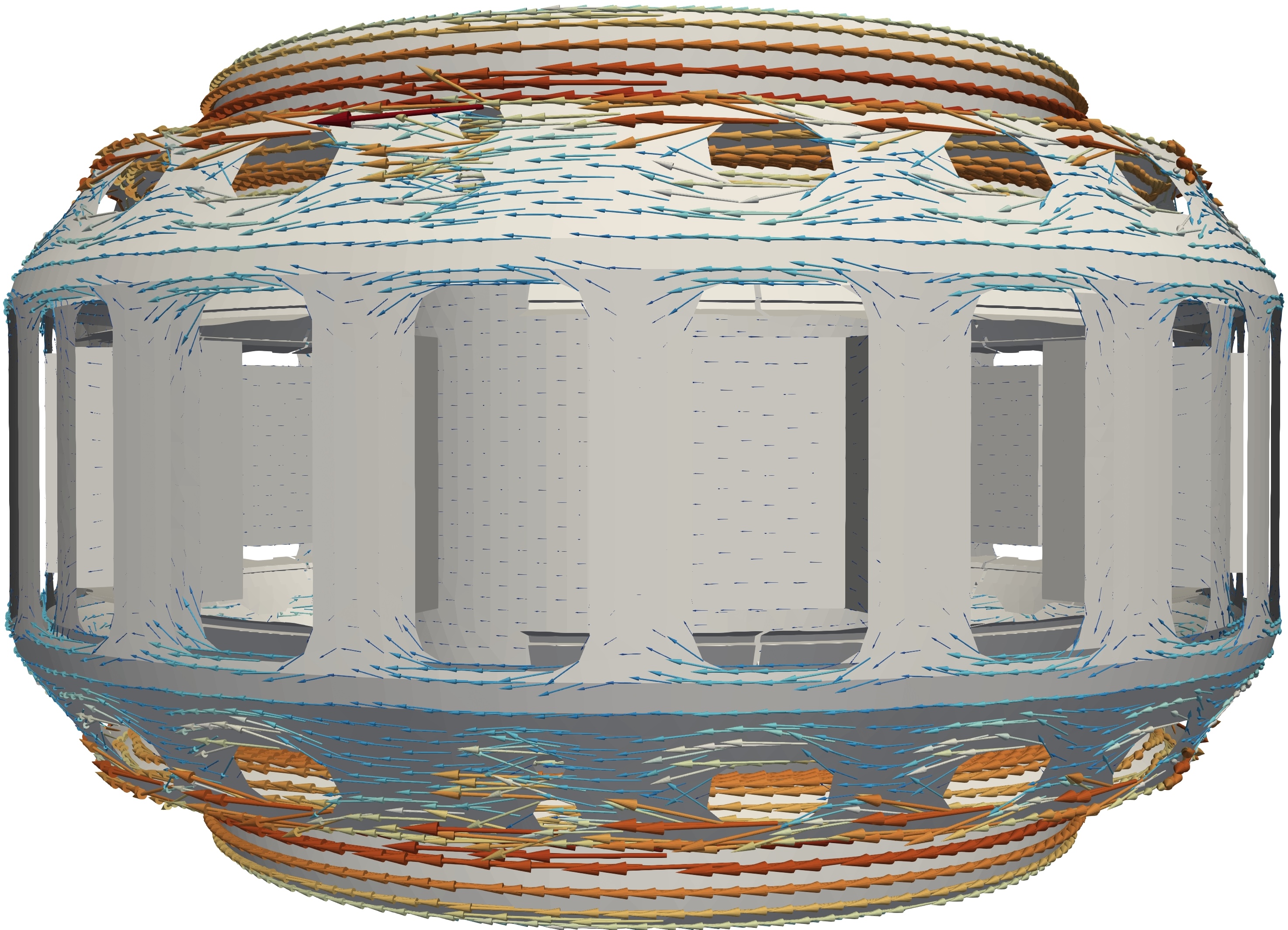}
    \caption{The surface current vectors of the Nominal case, reconstructed from the frequency-domain solution at phase \(\omega t=\pi/4\).}
    \label{fig:surface_current}
\end{figure}

In this frequency-oriented formulation, physical quantities are represented by the real components of phasors with complex amplitudes, equivalent to assuming a fixed-frequency, plane-wave time evolution. Mutual inductance drives the in-phase component of the induced eddy currents relative to the oscillating coils, while resistance governs the out-of-phase component. After ThinCurr solves for the solution in frequency space (assuming steady state is reached) for these phase-lagging eddy currents, the physical normal field on the control surface is reconstructed as a function of time, accounting for contributions from both the eddy currents and the driver coils. The previous GPEC coupling workflow for time-dependent EFs then follows -- Fourier analysis of the fields was performed, and the $n=1$ normal field spectra within one period of the divertor current drive were fed into GPEC for dominant mode overlap calculation. In this study, the overlap normalized to the $1\text{ kA}$ divertor coil current ($\delta / I_{DIVC}\text{, kA}^{-1}$) was used as the metric for the susceptibility of the core to magnetic locking caused by the AC driver. Furthermore, the impact of the VV eddy currents was isolated by comparing a conducting case against a vacuum case (where the VV is deactivated and only the oscillating divertor coils are present). The sensitivity of $\delta / I_{DIVC}$ values to a $10\text{ mm}$ shift (aggressive than the $3\text{ mm}$ misalignment ceiling) in the x-direction of the divertor coil system and to the non-axisymmetric port covers on the VV was also examined (Fig.~\ref{fig:Mesh}b). When shifted by the prescribed amount, the coils do not intersect any other modeled components.

\begin{figure}[htbp]
    \begin{subfigure}[c]{\linewidth}
        \centering
        \includegraphics[width=\linewidth]{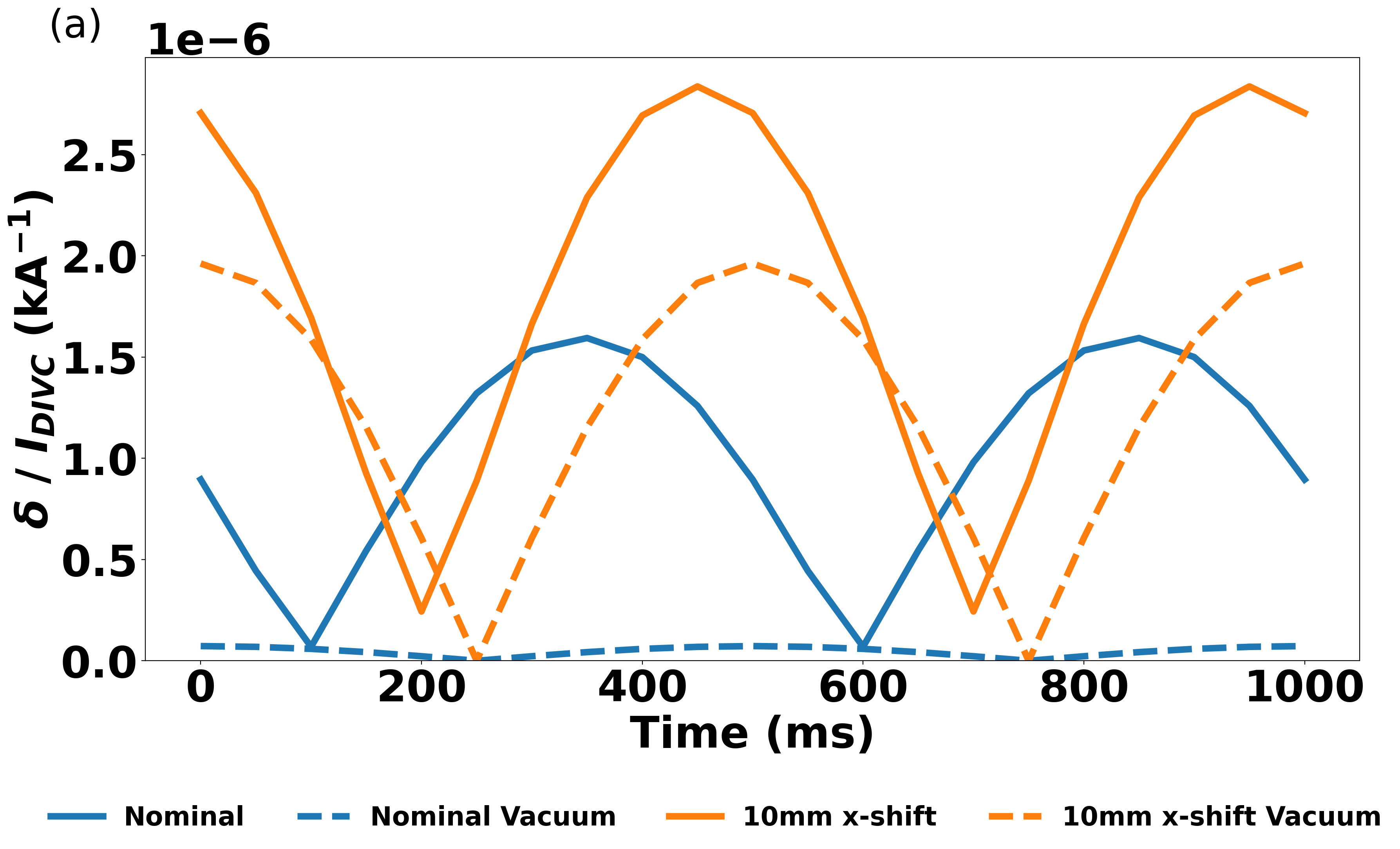}
        \label{fig:divertor_overlap:a}
    \end{subfigure}
        
    \begin{subfigure}[c]{\linewidth}
        \centering
        \includegraphics[width=\linewidth]{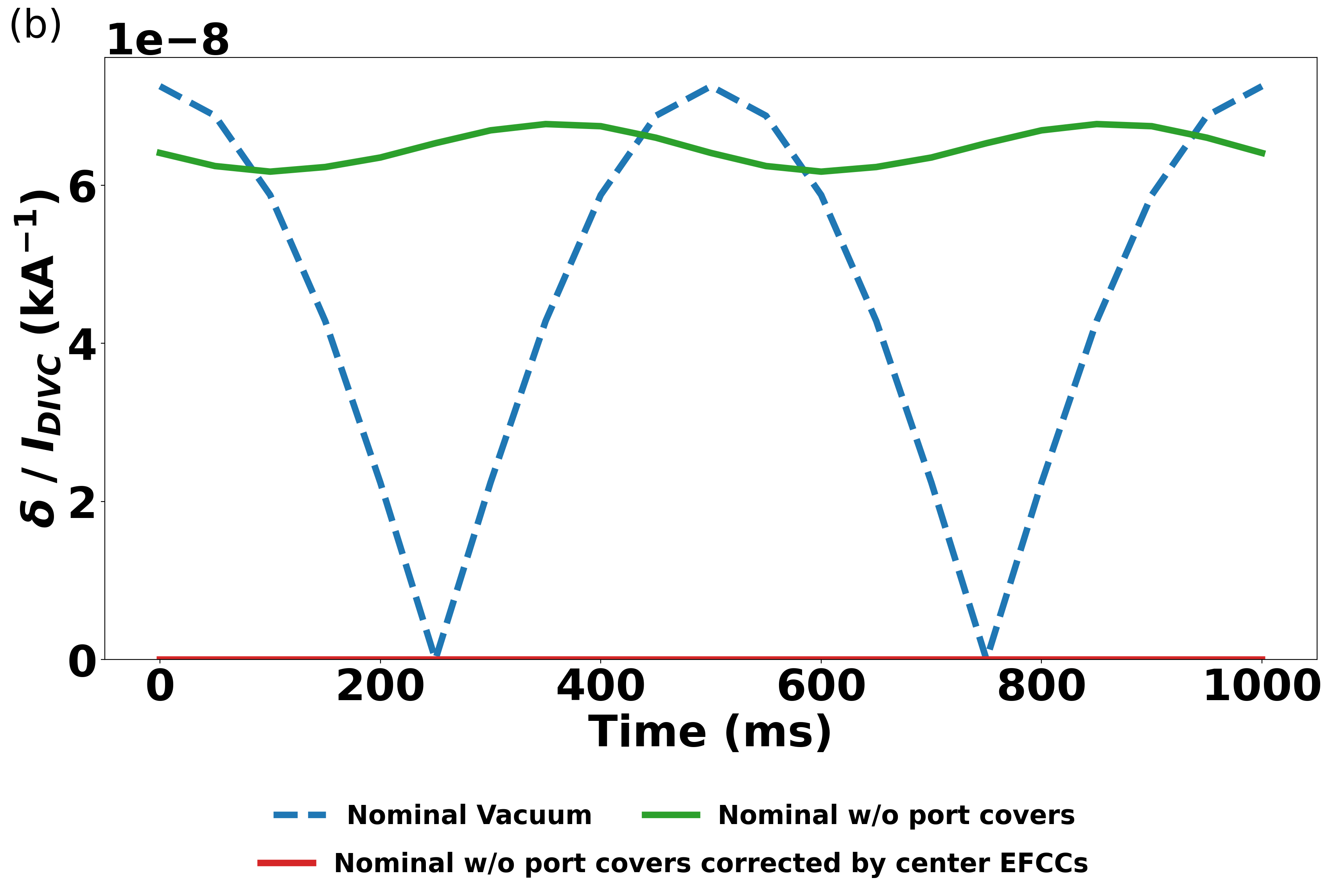}
        \label{fig:divertor_overlap:b}
    \end{subfigure}
    \caption{The single-period trace of $n=1$ dominant mode overlap magnitude per $\text{kA}$ of divertor coil sweeping ($24\text{ kA-turn}$ if considering coil turns) during flat-top, with five combinations of coil positions and VV activation. (a) Four scenarios with uneven VV port covers, whose $n=1$ perturbation outweighs VV eddy-current screening. Eddy currents are also proven to phase-shift the perturbation and thus the overlap magnitude. An x-shift of coils resembles an $n=1$ perturbation, elevating the overlap baseline. (b) Successful eddy current shielding demonstrated in the VV mesh without port covers with nominal divertor coil positions. Its dominant mode overlap can be canceled to the level of numerical noise by optimized midplane SPARC EFCCs.}
    \label{fig:divertor_overlap}
\end{figure}

The time evolutions of $\delta / I_{DIVC}$ across a full sweep period ($T = 1\text{ s}$) are shown in Figure~\ref{fig:divertor_overlap}. The temporal phase shifts of the ``Nominal'', ``10mm x-shift'', and ``Nominal w/o port covers'' scenarios relative to the two mutually in-phase Vacuum scenarios were $111.67^\circ$, $35.24^\circ$, and $101.94^\circ$, respectively. Although eddy currents are generally thought to be shield coil currents and reduce the overall perturbation, a comparison between the Nominal case and the Nominal Vacuum case surprisingly reveals the opposite (Fig.~\ref{fig:divertor_overlap}a). It turns out that when the driving coils themselves drive a low $n=1$ field, the contribution from the uneven VV port covers can become significant enough to outweigh the shielding effects and enhance the total $n=1$ perturbation. When the port covers are removed, eddy-current shielding reemerges as the lowering of the peak in the oscillatory $\delta/I_{DIVC}$ (Fig.~\ref{fig:divertor_overlap}b). 

Returning to the cases with VV port openings (Fig.~\ref{fig:divertor_overlap}a), the two Nominal configurations produce a lower overlap than the two $10\text{ mm}$-shifted configurations, confirming the intuition that toroidal asymmetries in coil alignments can exacerbate the non-axisymmetric $n=1$ EF coupling. The shift alters the coupling geometry and modifies the eddy current paths in a way that significantly reduces the phase shift by $76.43^\circ$. Therefore, the dynamic control of EFCCs would depend not only on the ongoing plasma events and active coil operations but also on the assembly tolerances. Frequency response analyses enabled by the innovative coupling workflow described in this work could also drive future EFCC design studies.

This same frequency-response formalism extends directly to the design of the corresponding $n=1$ correction field, realized here (as an example) through the midplane rows of SPARC EFCCs \cite{LoganSPARCEF} operating in a VV without port covers (Fig.~\ref{fig:div_coil}). Suppressing the divertor-driven resonant coupling requires the EFCCs to produce a compensating perturbation whose projection onto the dominant mode is equal in magnitude and opposite in phase to that of the divertor. Therefore, reproducing the divertor coils' sweep frequency ($1\text{ Hz}$) and overlap magnitude $\delta$ alone is insufficient: the correction must also match the phase of the \textit{signed} complex overlap with the dominant mode $\bm{v_{1}}$ (rather than the temporal phase shifts of the overlap magnitudes quantified above). Furthermore, because the VV eddy currents impose a spatially non-uniform phase lag, this complex overlap rotates toroidally over a sweep period, requiring the corrective field to co-rotate and preserve anti-alignment throughout. The correction is accordingly assembled as the superposition of the six coil contributions (assumed to be independent of each other), each driven at a current amplitude and a temporal phase (specified in Table~\ref{tab:efcc_currents}) such that the net overlap vanishes to numerical noise
\begin{equation}
  \bm{v^\dagger_{1}}\Big(\bm{\tilde{b}^x_{DIVC}} + \sum_{i=1}^{6}\bm{\tilde{b}^x_{EFCC,i}}\Big) \approx 0,
  \label{eq:efcc_solve}
\end{equation}
where $\bm{\tilde{b}^x_{EFCC,i}}$ denotes the $n=1$ poloidal perturbation spectrum produced by the $i$-th coil at its prescribed current. In the bare VV, the rotating $n=1$ field from the six $1\text{ Hz}$ coils could correct the $\delta/I_{DIVC}$ due to the $1\text{ Hz}$ divertor coil sweep at nominal position (Fig.~\ref{fig:divertor_overlap}b) while demanding only ${\sim}12$~A-turn per EFCC (Table~\ref{tab:efcc_currents}), well within its EF correction capacity \cite{LoganSPARCEF}.

\begin{table}
\centering
\caption{Optimized mid-plane EFCC $n=1$ correction currents (phasors at $1\text{ Hz}$) per \text{kA} of DIVC current (or per $24\text{ kA-turn}$ if considering coil turns simulated) and phases relative to the DIVC drive. The near-uniform amplitudes with a monotonic phase progression constitute a rotating $n=1$ antenna.}
\label{tab:efcc_currents}
\begin{tabular}{ccc}
\hline
Coil & $|I|$ [A-turn] & Phase [degrees] \\
\hline
1 & 12.24 & $-74.50$ \\
2 & 12.81 & $-130.70$ \\
3 & 11.81 & $+169.83$ \\
4 & 12.24 & $+105.50$ \\
5 & 12.81 & $+49.30$ \\
6 & 11.81 & $-10.17$ \\
\hline
\end{tabular}
\end{table}

\section{Summary}

To extend the ideal-MHD magnetic analyses of static EFs to time-dependent eddy-current sources generated by device-specific coils and VV during dynamical plasma phases, we introduced a workflow that couples the 3D electromagnetic modeling of ThinCurr to the perturbed-equilibrium stability analysis of GPEC. The workflow calculates the normal field on a ``control'' surface that GPEC desires, Fourier-analyzes it into poloidal spectra, and passes the $n=1$ spectrum to GPEC as a perturbation, which returns the response of an equilibrated plasma and the dominant-mode overlap $\delta$ that quantifies core susceptibility. 

We first applied the workflow to SPARC flat-top transients and found that resistive eddy currents in VV with non-axisymmetric port covers can screen the $n=1$ REMC field by up to $34\%$ for fast transients. Although this screening weakens as the transient slows, the overall perturbation also decreases such that, with a transient peak rise of $1.5\%$ of the flat-top plasma current, $\delta_{peak}$ values remain below the nominal critical mode-locking threshold $\delta_c = 1.1 \times 10^{-4}$ projected for SPARC L-mode plasmas \cite{LoganSPARCEF}. 

We then applied the workflow to a $1\text{ Hz}$ divertor coil sweep, now performing the simulation in frequency space. Port covers on VV were also shown to contribute substantially to the $n=1$ overlap of VV eddy currents. As expected, the inclusion of eddy currents introduces amplitude and phase shifts to the current-normalized overlap $\delta / I_{DIVC}$; here, the non-axisymmetric port covers on the VV were found to be responsible for an unexpected enhancement of the $n=1$ perturbation, outweighing the eddy-current shielding. A $10\text{ mm}$ coil x-shift (larger than the $\leq3\text{ mm}$ alignment target) could additionally raise the baseline overlap while significantly cutting the eddy-current phase shift. The workflow also enables the cancellation of divertor coil sweep up to numerical noise by informing SPARC midplane EFCCs' current amplitudes and phases relative to the divertor drive. Throughout the exemplary studies, this novel ThinCurr-GPEC coupling serves as a general tool bridging 3D thin-conductor electromagnetics and perturbed-equilibrium ideal-MHD stability, with the prospect of probing the magnetic implications of novel induced/driving current sources and conducting geometries in future devices.

\section*{Acknowledgment}
This work is supported by the U.S. Department of Energy under DE-SC0024898 and DE-SC0021968, by Columbia University, by Commonwealth Fusion Systems, and by the ITER Monaco Fellowship Programme. The views and opinions expressed herein do not necessarily reflect those of the ITER Organization.

\section*{References}
\bibliographystyle{iopart-num}
\bibliography{references}

\end{document}